\documentclass[11pt]{article}
\usepackage[T1]{fontenc}
\usepackage[utf8]{inputenc}
\usepackage{textcomp}
\usepackage[a4paper,margin=1in]{geometry}
\usepackage{amsmath,booktabs,natbib}
\usepackage[colorlinks=true,urlcolor=blue,linkcolor=black,citecolor=black]{hyperref}
\usepackage{setspace}
\title{Higher betting with physical dice: Evidence from a one-shot lottery}
\author{Philipp Külpmann\thanks{Institute of Economics, Corvinus University of Budapest, F\H{o}v\'{a}m t\'{e}r 8, 1093 Budapest, Hungary; Vienna Center for Experimental Economics, University of Vienna, Oskar-Morgenstern-Platz 1, 1090 Vienna, Austria. Corresponding author: \href{mailto:philipp.kulpmann@uni-corvinus.hu}{philipp.kulpmann@uni-corvinus.hu}.}
\and Marieke Pahlke\thanks{Department of Operations Research and Actuarial Sciences, Institute of Operations and Decision Sciences, Corvinus University of Budapest, F\H{o}v\'{a}m t\'{e}r 8, 1093 Budapest, Hungary.
}}
\date{}

\begin{document}
\maketitle

\begin{abstract}
Do people bet more often when a lottery is settled by a physical die roll than by a computer draw?
In a laboratory experiment, 147 participants chose between a 50\% chance of winning £5 and a guaranteed £1.80.
The betting rate was 7.5 percentage points higher with the physical die ($p=.0154$).
Across seven regressions, with and without controls, the estimated difference ranged from 7.5 to 12.5 percentage points.
Thus, the way a lottery is settled can affect how much risk people take in the lab, even when the stated odds and payoffs are the same.
\end{abstract}



\section{Introduction}

Experiments use monetary lotteries to study willingness to bear financial risk.
Turning these choices into payments requires a procedure for generating outcomes, such as a physical die or a computer-generated draw.
Equal stated odds and payoffs make the monetary alternatives equivalent, but they need not make the procedures behaviorally interchangeable.

If lottery choices depend on how the outcome is determined, switching from physical dice to computer draws can change measured risk taking even when monetary incentives stay the same. This complicates comparisons across laboratories and across lab and online settings, where differences in betting may reflect both the resolution procedure and participants’ risk preferences. We test whether betting changes when a physical die or a computer determines the outcome of the same lottery.

We compare betting when a physical die or a computer resolves a single monetary lottery. Participants choose between a 50\% chance of \pounds5, otherwise zero, and a certain \pounds1.80. Betting is 7.5 percentage points more frequent under the physical-die procedure. The difference remains positive after controlling for risk aversion, earnings, age, and gender.

The closest comparison is \citet{Oeberst2015}, who find more risky choice after computerized sampling than after physical ball draws.
In their experiment, before deciding whether to bet, participants sampled possible outcomes either on a computer or by drawing balls. In both groups, a card draw determined whether the bet paid out.
%Their lottery offers a 10\% chance of winning and the same expected payoff as the safe option; ours offers a stated 50\% chance and a higher expected payoff.
\citet{CharnessChemayaTrujano2023} likewise study experience before a subsequent choice, finding changes in lottery choices after unpaid physical-dice practice.
Our treatment instead changes how the paid outcome of an explicitly described bet is resolved.

Other experiments ask whether people bet differently depending on who makes the draw.
\citet{CharnessGneezy2010} find a preference for rolling a die without a corresponding change in investment.
Using the Bomb Risk Elicitation Task, \citet{FilippinCrosetto2016} vary participant versus experimenter rolling, experience with dice, and active selection of boxes, finding no effects on risky choices or winning beliefs.
By contrast, \citet{MartinezBonnefonHoskens2009} find greater wagering when participants draw balls themselves rather than having a dealer draw, without a corresponding increase in illusory control.

Preferences over procedures can also influence financial exposure.
\citet{Li2011} finds that participants invested less when they could not use their preferred method of choosing which numbers to bet on. However, only around 5\% reported that choosing the numbers themselves improved their chances of winning.
\citet{Catovic2025} finds that preferences for personal rather than computerized number selection depend on the payoff distribution.
These studies concern the selection of winning numbers; our experiment compares betting under physical and computerized resolution of the same stated monetary alternatives.

\section{Experimental design}

The main task consists of a single binary choice.
The risky option pays \pounds5 with stated probability 50\% and zero otherwise; the safe option pays \pounds1.80 for certain.
50 \% was in both treatments framed as the roll of a 10-sided dice (5 or higher wins, 50\%).
In the computer treatment, participants are told that the computer will perform the roll at the end of the experiment.
In the physical condition, participants roll themselves.
Both scripts state that all outcomes are equally likely.

The analysis contains 147 participants from six sessions: 75 in the physical condition and 72 in the computer condition.
%One physical and one computer session were assigned within each block: day 1, day 2 morning, and day 2 afternoon, with randomized condition order.\footnote{A separate 24-subject pilot is excluded because it changes the safe payment to \pounds1.60.}

The dice task was appended to the first experiment reported in \citet{KuelpmannKuzmics2022}, conducted at the DR@W Laboratory, University of Warwick, United Kingdom.
The sessions took place on 15--16 March 2016 and used z-Tree \citep{Fischbacher2007}. Participants were recruited from Warwick's subject pool through SONA. Mean age is 20.68 years (range 18--39); 92 of the 146 respondents reporting gender are female (63.0\%). Participants completed two strategic-game tasks, followed by a risk-elicitation multiple price list (MPL) task, the 11--20 money-request game \citep{AradRubinstein2012}
 and the dice choice used in this paper.
A questionnaire followed the dice task. Participants did not know their device condition during the preceding tasks.

The MPL task contained twenty choices between \pounds1 with a 50--90\% chance and offering \pounds2, \pounds3, \pounds5 or \pounds10 with a 10--50\% chance.
Both options paid zero otherwise.
The MPL task resolved in both treatments after the last decision using a computer.

Full instructions for both conditions appear in Online Appendix~A.4. Appendix~A.5 reproduces the computer and physical instruction and choice screens (Figures~A1--A2), showing the common payment options and condition-specific roll instructions.

\section{Results} \enlargethispage{\baselineskip}

The risky option is selected in 65 of 75 physical-condition decisions (86.67\%) and 57 of 72 computer-condition decisions (79.17\%).
We estimate the physical-minus-computer difference in the indicator for choosing the risky option by ordinary least squares.
We use a two-sided, null-imposed Webb wild cluster bootstrap (WCR11), clustered by session, evaluated over all possible 46,656 Webb weight vectors.\footnote{The six-point weights are designed for inference with few clusters \citep{Webb2023}.
Our design has an equal number of sessions per condition and nearly identical session sizes (24--26 participants), avoiding pronounced cluster imbalances that can impair wild cluster bootstrap inference \citep{MacKinnonWebb2018}.}
Table~\ref{tab:main} reports the resulting regression estimate of 7.5 percentage points, equivalent to 9.47\% of the computer betting rate.
Online Appendix~A.3 reports CR1S, CR2 and CR3 inference (Tables~A2--A4) and Webb confidence intervals (Table~A5) for these same seven specifications.

\begin{table}[htbp]
\centering
\caption{Risky choice: individual controls and all controls jointly}
\label{tab:main}
\footnotesize
\setlength{\tabcolsep}{3pt}
\begin{tabular*}{\linewidth}{@{\extracolsep{\fill}}l*{7}{c}@{}}
\toprule
 & (1) & (2) & (3) & (4) & (5) & (6) & (7) \\
 & Baseline & \shortstack{Risky\\share} & \shortstack{Money\\request} & \shortstack{Prior\\earnings} & Age & Gender & \shortstack{All\\controls} \\
\midrule
Physical die & 0.0750\textsuperscript{**} & 0.0929\textsuperscript{**} & 0.0759\textsuperscript{**} & 0.0772\textsuperscript{**} & 0.0821\textsuperscript{**} & 0.0889\textsuperscript{**} & 0.1249\textsuperscript{**} \\
 & (0.0216) & (0.0250) & (0.0250) & (0.0226) & (0.0205) & (0.0189) & (0.0250) \\
 & [0.0154] & [0.0154] & [0.0249] & [0.0166] & [0.0135] & [0.0188] & [0.0118] \\
\addlinespace[2pt]
Risky share &  & 0.6659\textsuperscript{***} &  &  &  &  & 0.7534\textsuperscript{***} \\
 &  & (0.1035) &  &  &  &  & (0.1674) \\
 &  & [0.0078] &  &  &  &  & [0.0093] \\
\addlinespace[2pt]
Money request (11-20) &  &  & 0.0097 &  &  &  & 0.0167 \\
 &  &  & (0.0186) &  &  &  & (0.0149) \\
 &  &  & [0.6146] &  &  &  & [0.3845] \\
\addlinespace[2pt]
Prior earnings (GBP) &  &  &  & 0.0050 &  &  & 0.0038 \\
 &  &  &  & (0.0087) &  &  & (0.0083) \\
 &  &  &  & [0.6061] &  &  & [0.6826] \\
\addlinespace[2pt]
Age (years) &  &  &  &  & 0.0119 &  & 0.0203 \\
 &  &  &  &  & (0.0061) &  & (0.0071) \\
 &  &  &  &  & [0.1838] &  & [0.1470] \\
\addlinespace[2pt]
Female &  &  &  &  &  & -0.0587 & -0.0436 \\
 &  &  &  &  &  & (0.0763) & (0.0714) \\
 &  &  &  &  &  & [0.4510] & [0.5360] \\
\addlinespace[2pt]
Constant & 0.7917 & 0.4435\textsuperscript{***} & 0.6206 & 0.7404\textsuperscript{***} & 0.5417\textsuperscript{**} & 0.8276\textsuperscript{***} & -0.3337 \\
 & (0.0000) & (0.0561) & (0.3274) & (0.0900) & (0.1286) & (0.0481) & (0.3990) \\
 & [n/a] & [0.0085] & [0.1347] & [0.0090] & [0.0224] & [0.0030] & [0.5364] \\
\addlinespace[2pt]
\midrule
Observations & 147 & 147 & 147 & 147 & 147 & 146 & 146 \\
R-squared & 0.0100 & 0.0630 & 0.0132 & 0.0151 & 0.0155 & 0.0195 & 0.1029 \\
Adjusted R-squared & 0.0031 & 0.0500 & -0.0005 & 0.0014 & 0.0018 & 0.0058 & 0.0642 \\
\bottomrule
\end{tabular*}
\par\smallskip
\begin{minipage}{\linewidth}
\footnotesize Notes: Dependent variable: risky choice (1 = lottery selected). All columns include the physical-die indicator and a constant.
Columns (2)-(6) add the indicated control separately; column (7) includes all five controls.
OLS coefficients are in probability units.
Parentheses contain CR1S standard errors clustered by session.
Square brackets contain two-sided Webb WCR11 p-values, evaluated over all 46,656 Webb weight vectors.
The baseline intercept has zero observed clustered variance, so its Webb p-value is undefined (n/a).
Risky share records choices of MPL option 2, the risky choice.
Money request is the amount requested in the 11--20 game.
Prior earnings is the earnings in prior parts (which was not known to the participants at the time of the decision).
Male is the gender reference category. One missing gender response reduces the sample in columns (6)-(7).\\
Stars are based on the Webb p-values: *** p $<$ 0.01, ** p $<$ 0.05, * p $<$ 0.10.
\end{minipage}
\end{table}

The physical-die estimate remains positive with each control separately and equals 12.49 percentage points with all five controls ($p=.0118$).
Risky share in the MPL has a positive coefficient in both its individual and joint specifications, with Webb $p<.01$. The other control coefficients do not reject zero at 10\%.

The physical-die coefficient remains positive when any one session is omitted in each of the seven specifications.\footnote{In the joint model, the physical-die coefficient is significant at the 5\% level using CR1S, CR2 and CR3 cluster-robust variance estimators.
CR3 does not reject at 5\% when controlling only for the money request or prior earnings.
For the joint model, CR1S gives $p=.0041$, CR2/Satterthwaite gives $p=.0132$ and CR3 gives $p=.0247$. CR3 gives $p=.0689$ with the money request alone and $p=.0604$ with prior earnings alone.}

\section{Discussion and conclusion}

Betting is 7.5 percentage points more frequent under the physical-die procedure than under the computerized resolution of the same stated lottery.
The estimated difference remains positive after controlling for risk aversion, earnings, age and gender, among other factors.

Several explanations can account for this difference.
Participants may be more familiar with physical dice or place greater trust in a physical roll than in computer-generated outcomes.
Such differences could affect their confidence in the stated winning probability.
Alternatively, physically rolling a die may add anticipated enjoyment to gambling, increasing the attractiveness of the bet even when perceived winning probabilities remain unchanged. % TODO: Add the addiction literature from before?
These channels are not separately measured in our experiment.
Another open question is whether the physical-die procedure increases betting broadly or mainly among a few participants who would choose a physical die if given the option.

The findings indicate that the procedure used to resolve a lottery matters when implementing and especially when comparing experimental measures of risk taking.

\section*{Funding}
The experiment was part of the project reported in \citet{KuelpmannKuzmics2022}, which received support from the German Research Foundation (DFG, grant KU 3071/1).
This research was also supported by the National Research, Development and Innovation Office of Hungary (NRDI Office, grant STARTING-24 150299).

\section*{Ethics approval}
The shared experiment received approval from the University of Warwick Humanities and Social Sciences Research Ethics Sub-Committee on 2 March 2016 (reference 66/15-16:DR@W).
All participants provided informed consent before taking part in the experiment.

\section*{Data availability}
Data and the R scripts used for this paper are available on \href{https://doi.org/10.5281/zenodo.25059337}{Zenodo}.
Public materials for the shared experiment, including strategic-game choice data and z-Tree code, are available in the \href{https://github.com/PhilippKuelpmann/comparing-theories-of-one-shot-play}{GitHub repository}.

\section*{Declaration of generative AI and AI-assisted technologies in the manuscript preparation process}
During preparation of this manuscript, the authors used ChatGPT/Codex (OpenAI Versions 6.1 and 6.2) for drafting and editing, and assistance with R and LaTeX code.
The authors take full responsibility for the content of the manuscript.

\bibliographystyle{apalike}
\bibliography{references}

@article{AradRubinstein2012,
  author = {Arad, Ayala and Rubinstein, Ariel},
  title = {The 11--20 Money Request Game: A Level-k Reasoning Study},
  journal = {American Economic Review},
  year = {2012},
  volume = {102},
  number = {7},
  pages = {3561--3573},
  doi = {10.1257/aer.102.7.3561}
}

@article{KuelpmannKuzmics2022,
  author = {K{\"u}lpmann, P. and Kuzmics, C.},
  title = {Comparing theories of one-shot play out of treatment},
  journal = {Journal of Economic Theory},
  year = {2022},
  volume = {205},
  pages = {105554},
  doi = {10.1016/j.jet.2022.105554}
}

@article{Oeberst2015,
  author = {Oeberst, A. and Haberstroh, S. and Gnambs, T.},
  title = {Not really the same: Computerized and real lotteries in decision making research},
  journal = {Computers in Human Behavior},
  year = {2015},
  volume = {44},
  pages = {250--257},
  doi = {10.1016/j.chb.2014.10.060}
}

@article{CharnessGneezy2010,
  author = {Charness, G. and Gneezy, U.},
  title = {Portfolio choice and risk attitudes: An experiment},
  journal = {Economic Inquiry},
  year = {2010},
  volume = {48},
  number = {1},
  pages = {133--146},
  doi = {10.1111/j.1465-7295.2009.00219.x}
}

@article{FilippinCrosetto2016,
  author = {Filippin, A. and Crosetto, P.},
  title = {{Click'n'Roll}: No evidence of illusion of control},
  journal = {De Economist},
  year = {2016},
  volume = {164},
  number = {3},
  pages = {281--295},
  doi = {10.1007/s10645-016-9282-3}
}

@article{Li2011,
  author = {Li, K. K.},
  title = {Preference towards control in risk taking: Control, no control, or randomize?},
  journal = {Journal of Risk and Uncertainty},
  year = {2011},
  volume = {43},
  number = {1},
  pages = {39--63},
  doi = {10.1007/s11166-011-9122-4}
}

@article{MartinezBonnefonHoskens2009,
  author = {Martinez, Fr{\'e}d{\'e}ric and Bonnefon, Jean-Fran{\c{c}}ois and Hoskens, Julie},
  title = {Active involvement, not illusory control, increases risk taking in a gambling game},
  journal = {Quarterly Journal of Experimental Psychology},
  year = {2009},
  volume = {62},
  number = {6},
  pages = {1063--1071},
  doi = {10.1080/17470210802602524}
}

@article{Fischbacher2007,
  author  = {Fischbacher, Urs},
  title   = {{z-Tree}: Zurich toolbox for ready-made economic experiments},
  journal = {Experimental Economics},
  year    = {2007},
  volume  = {10},
  number  = {2},
  pages   = {171--178},
  doi     = {10.1007/s10683-006-9159-4}
}

@article{Webb2023,
  author  = {Webb, Matthew D.},
  title   = {Reworking wild bootstrap-based inference
             for clustered errors},
  journal = {Canadian Journal of Economics},
  year    = {2023},
  volume  = {56},
  number  = {3},
  pages   = {839--858},
  doi     = {10.1111/caje.12661}
}

@article{MacKinnonWebb2018,
  author  = {MacKinnon, James G. and Webb, Matthew D.},
  title   = {The wild bootstrap for few (treated) clusters},
  journal = {The Econometrics Journal},
  year    = {2018},
  volume  = {21},
  number  = {2},
  pages   = {114--135},
  doi     = {10.1111/ectj.12107}
}

@article{CharnessChemayaTrujano2023,
  author = {Charness, G. and Chemaya, N. and Trujano-Ochoa, D.},
  title = {Learning your own risk preferences},
  journal = {Journal of Risk and Uncertainty},
  year = {2023},
  volume = {67},
  pages = {1--19},
  doi = {10.1007/s11166-023-09413-3}
}

@article{Catovic2025,
  author = {Catovic, I.},
  title = {Distribution-dependent number preferences},
  journal = {Journal of the Economic Science Association},
  year = {2025},
  volume = {11},
  pages = {279--287},
  doi = {10.1017/esa.2025.10026}
}
\end{document}